\documentclass[aps,prfluids,reprint,floatfix,amsmath,amssymb,longbibliography]{revtex4-2}
\usepackage{graphicx}
\usepackage{tabularx}
\usepackage{tikz}
\usepackage{comment}
\usepackage[english]{babel}
\addto\captionsenglish{}
\usepackage[hidelinks]{hyperref}

\begin{document}
\title{Passive Contact-Line Pinning by Interfacial Energy Design: Theory and Experiment}
\author{J. Whitehead}
\author{L. Hunt}
\author{R. Narayanan}
\affiliation{Department of Chemical Engineering, University of Florida, Gainesville, FL 32611, USA}

\date{\today}

\begin{abstract}
A prescribed contact-line position is often essential for realizing the boundary conditions assumed in theories of interfacial instability. We develop a thermodynamic criterion for designing such a constraint through spatial modification of solid-fluid interfacial energies. For a cylindrical container in the limit of negligible gravitational deformation, minimization of the free energy identifies the contact angle at which a flat interface is preferred. A coating that shifts the wetting preference across this critical angle provides a passive means of pinning the contact line. Experiments with nearly density-matched liquids illustrate the principle. Its effectiveness is then tested in two distinct problems: the loss of equilibrium of a pendent drop and parametrically forced Faraday waves. Measured critical drop volumes differ from pinned-boundary predictions by 0.2-14.1\%, and all drops detach symmetrically. In the Faraday experiments, the contact line remains stationary on the modified surface while the interface oscillates. These results demonstrate the utility of an equilibrium-based design criterion for imposing contact-line constraints in deforming fluid interfaces.
\end{abstract}
\maketitle
\section{Introduction}
The stability of a fluid interface depends not only on the properties of the fluids but also on the conditions at the three-phase contact line \cite{wilson2022role}. A freely moving contact line and a pinned contact line admit different interface shapes and instability modes. Realizing the prescribed boundary condition experimentally is therefore essential for meaningful comparisons with theory. Contact-line control is also relevant to microfluidic devices and thermal management \cite{surfaceStresses,jo2016single}, particularly under reduced gravity, where capillary forces can dominate the interface geometry.

Here we ask how a pinned contact line can be established by modifying interfacial energies rather than by active control. We first derive a thermodynamic criterion for selecting the surface treatment and demonstrate the reversal of wetting preference experimentally. We then test whether the resulting constraint persists during large interface deformation, using the critical volume of a pendent drop as a quantitative test and Faraday waves as a qualitative demonstration of contact-line motion.

\section{Thermodynamic criterion for pinning}
The stable, equilibrium configuration of two immiscible fluids can be determined by minimizing the system's free energy \cite{shell2015thermodynamics}, an approach also employed in Ref.~\cite{myshkis1987low}. Consider two immiscible fluids of equal volume in a cylindrical container of radius $R$ and height $H$. At fixed temperature and fluid volumes, neglecting the gravitational potential and configuration-independent contributions, the Helmholtz free energy is
\begin{equation}
 F=\gamma_{1,2}A_{1,2}+\gamma_{1,s}A_{1,s}+\gamma_{2,s}A_{2,s}.
\end{equation}
Here $A_{i,j}$ and $\gamma_{i,j}$ denote the area and energy per unit area of the interface between phases $i$ and $j$, and $s$ denotes the solid. Since $A_{1,s}+A_{2,s}=A_s$ is constant, the configuration-dependent energy becomes
\begin{equation}
 F=\gamma_{1,2}A_{1,2}-\Delta\gamma_s A_{1,s},\quad
 \Delta\gamma_s=\gamma_{2,s}-\gamma_{1,s}.
 \label{energy}
\end{equation}
At this stage, our approach differs from that in Ref.~\cite{myshkis1987low}. Rather than introducing an infinitesimal displacement of the interface into Eq.~\eqref{energy}, we note that, for a prescribed $A_{1,s}$, minimizing $F$ requires minimizing $A_{1,2}$ subject to the geometric and volume constraints. Within the axisymmetric configurations considered here, the minimizing interface is a spherical cap. This is consistent with the Young-Laplace equation in the absence of gravity, since a spherical cap has constant mean curvature.

\begin{figure}[t]
\centering
\includegraphics[width=.45\linewidth]{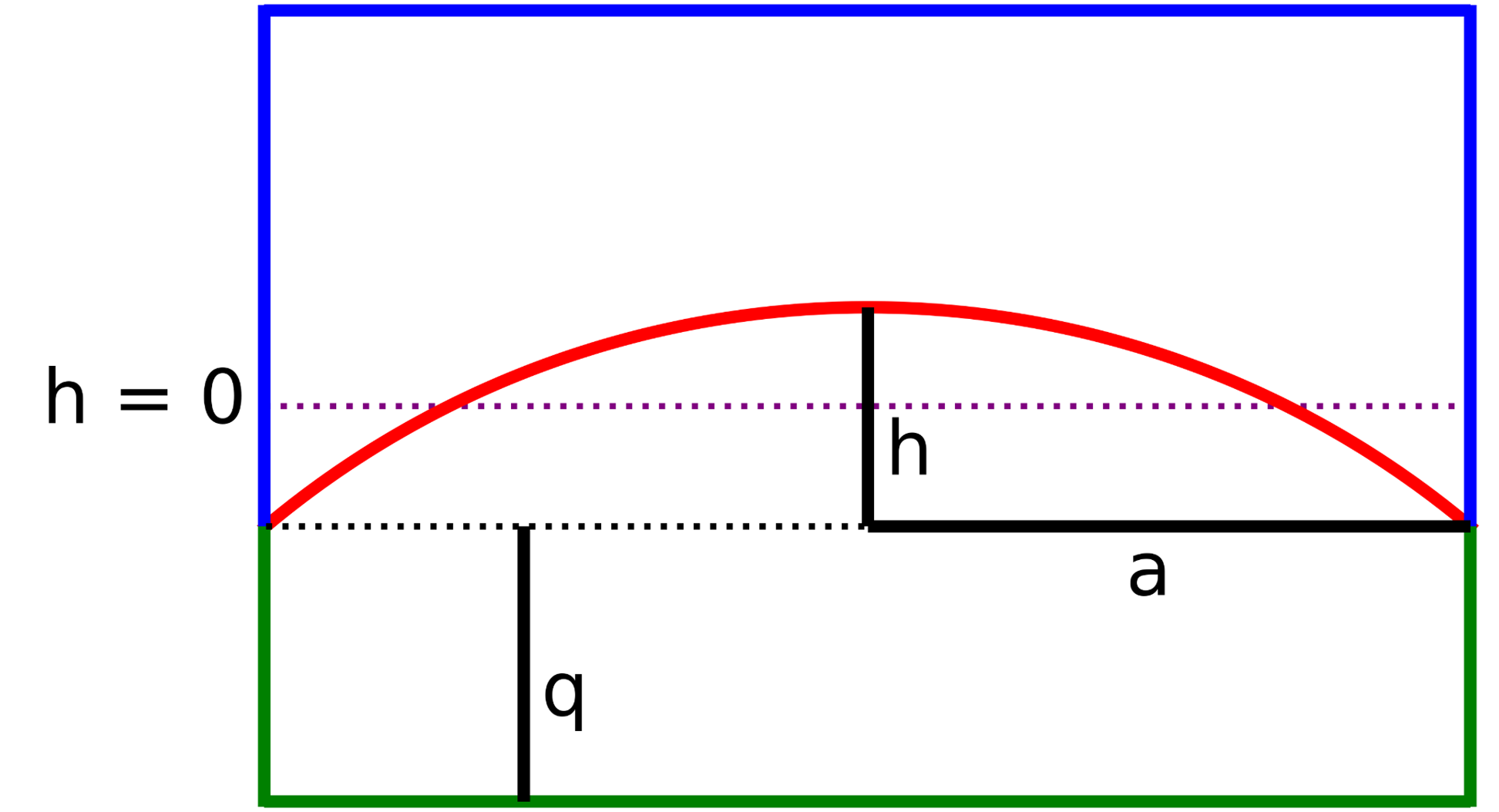}\hfill
\includegraphics[width=.45\linewidth]{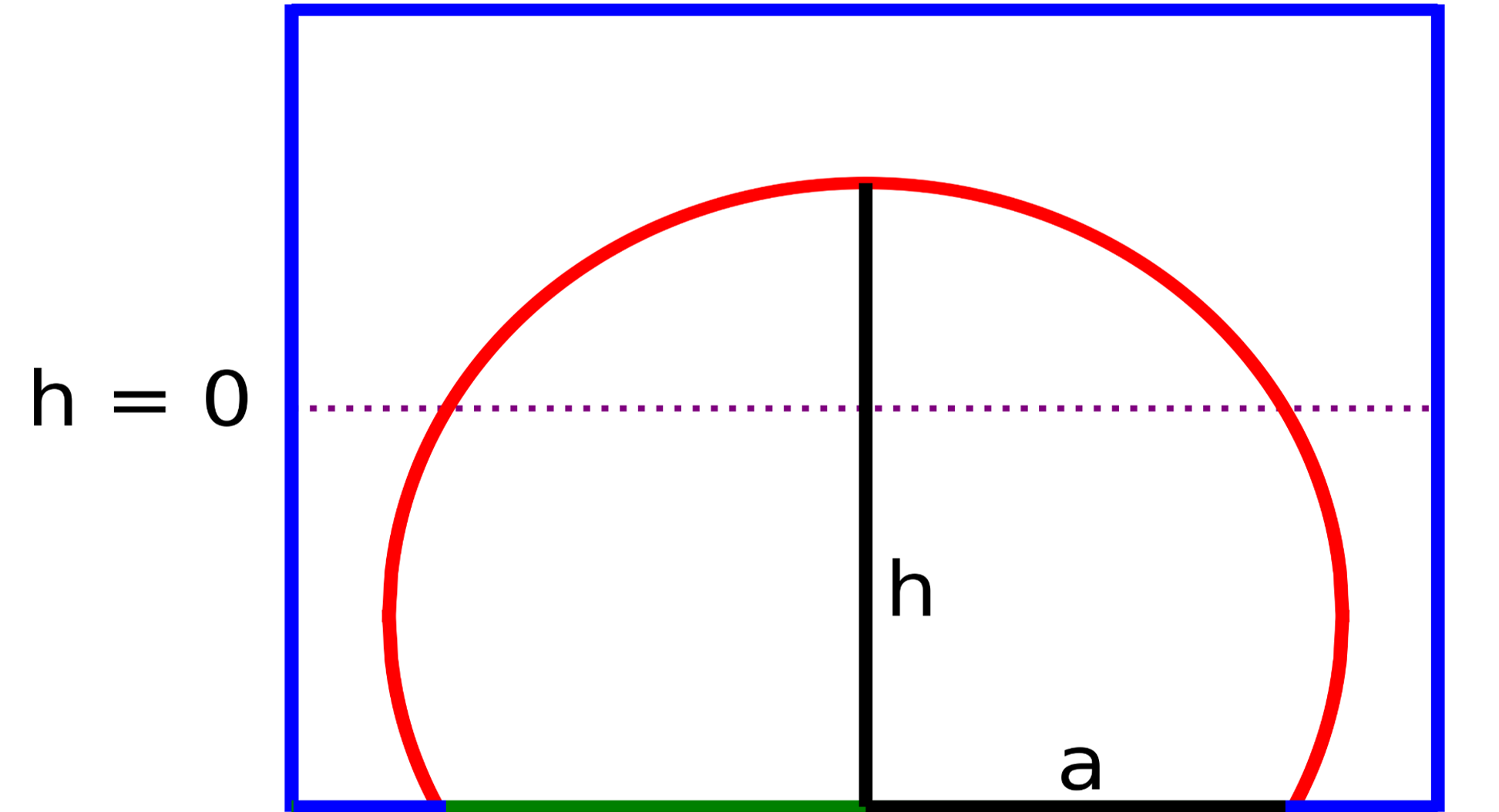}
\caption{Spherical-cap geometry for contact on the sidewall (left) and an end wall (right).}\label{geom}
\end{figure}

We consider two families of curves, one in which the contact line is on the sidewall, and one in which the contact line is on an end wall. The sidewall-contacting family determines the design criterion near a flat interface; end-wall configurations are considered below. Let $h$ be the signed cap height and $q$ the height of the contact line measured from the bottom (Fig.~\ref{geom}). Fluid 1 occupies the region below the interface. The cap volume and the fluid-fluid area are
\begin{align}
 V_{\rm cap}&=\frac{\pi h}{6}(3R^2+h^2),\\
 A_{1,2}&=\pi(R^2+h^2).
\end{align}
Volume conservation, $\pi R^2q+V_{\rm cap}=\pi R^2H/2$, gives
\begin{equation}
 q=\frac{H}{2}-\frac{h(3R^2+h^2)}{6R^2}.
 \label{q}
\end{equation}
The wetted solid area is $A_{1,s}=\pi R^2+2\pi Rq$. Substitution into Eq.~\eqref{energy}, and omission of constants, gives
\begin{equation}
 F(h)=\pi\gamma_{1,2}h^2+\frac{\pi\Delta\gamma_s}{3R}h(3R^2+h^2).
 \label{fh}
\end{equation}
Consequently the stationary interface satisfies
\begin{equation}
 2\gamma_{1,2}h+\frac{\Delta\gamma_s}{R}(R^2+h^2)=0.
 \label{stationary}
\end{equation}
The branch continuous through $h=0$ is
\begin{equation}
 \frac{h_{\rm eq}}{R}=-\frac{\Delta\gamma_s}{\gamma_{1,2}+\sqrt{\gamma_{1,2}^2-\Delta\gamma_s^2}},
\end{equation}
provided $|\Delta\gamma_s|<\gamma_{1,2}$ and the contact line remains on the sidewall. On this branch $F''(h_{\rm eq})=2\pi\sqrt{\gamma_{1,2}^2-\Delta\gamma_s^2}>0$. A flat interface therefore minimizes the free energy when $\Delta\gamma_s=0$. The other algebraic root has negative second derivative and is not a minimum.

Near the flat state,
\begin{equation}
 \frac{h_{\rm eq}}{R}=-\frac{\Delta\gamma_s}{2\gamma_{1,2}}+O\!\left[(\Delta\gamma_s/\gamma_{1,2})^3\right].
\end{equation}
The sign of $\Delta\gamma_s$ determines the direction of curvature, while its magnitude determines the departure from flatness.

For larger deformations the contact line may lie on an end wall. Let $a$ be the contact-line radius, $V_f=\pi R^2H/2$, and $r=(3V_f/4\pi)^{1/3}$. For an end-wall cap of height $u=|h|$ the volume constraint gives
\begin{equation}
 a^2=\frac{2V_f}{\pi u}-\frac{u^2}{3},\qquad 0<u\leq2r.
\end{equation}
The solid area wetted by fluid~1 is $\pi a^2$ for a cap of fluid~1 on the bottom ($h>0$), and $A_s-\pi a^2$ for a cap of fluid~2 on the top ($h<0$), where $A_s=2\pi R(R+H)$. Accordingly the configuration-dependent energy is
\begin{equation}
 F=\pi\gamma_{1,2}(a^2+h^2)-\Delta\gamma_s\begin{cases}
 A_s-\pi a^2,&h<0,\\
 \pi a^2,&h>0.
 \end{cases}
 \label{endenergy}
\end{equation}
Here the same energy reference as Eq.~\eqref{energy} is used. Writing $\sigma=\operatorname{sgn}(h)$, the stationary end-cap height satisfies
\begin{equation}
 u^3=\frac{3V_f(\gamma_{1,2}-\sigma\Delta\gamma_s)}{\pi(2\gamma_{1,2}+\sigma\Delta\gamma_s)}.
\end{equation}

The solid-fluid energies are eliminated using Young's equation, $\gamma_{i,s}=\gamma_{s,air}-\gamma_{i,air}\cos\theta_{i,s,air}$. Hence
\begin{equation}
 \Delta\gamma_s=\gamma_{1,air}\cos\theta_{1,s,air}-\gamma_{2,air}\cos\theta_{2,s,air}.
\end{equation}
The critical contact angle of fluid~2 in air is thus determined by
\begin{equation}
 \cos\theta_{2,c}=\frac{\gamma_{1,air}}{\gamma_{2,air}}\cos\theta_{1,s,air}.
 \label{critical}
\end{equation}

\begin{figure*}[t]
\centering
\includegraphics[width=.48\linewidth]{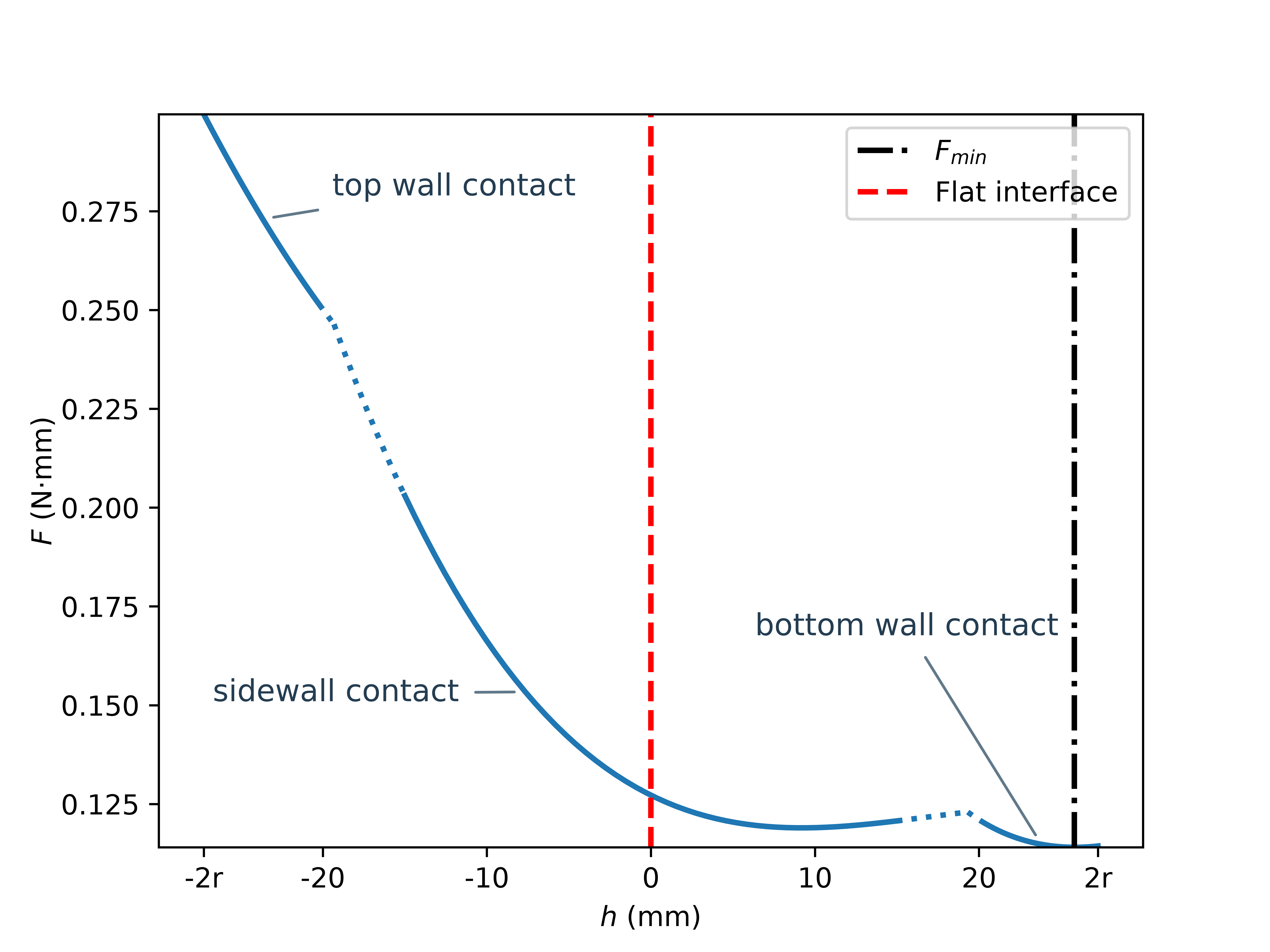}\hfill
\includegraphics[width=.48\linewidth]{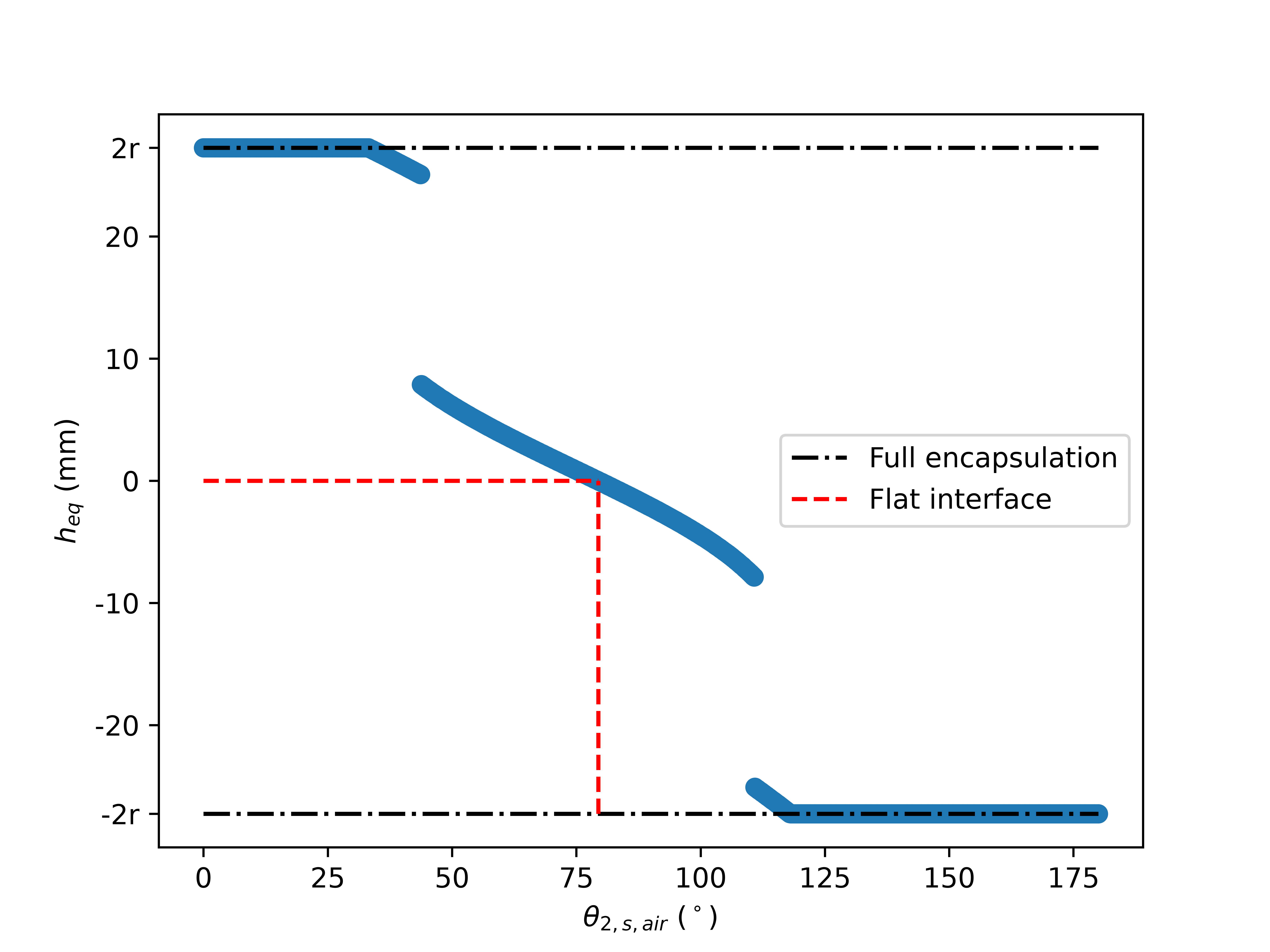}
\caption{Free energy as a function of cap height at $\theta_{2,s,air}=40^\circ$ (left) and equilibrium cap height as a function of $\theta_{2,s,air}$ (right). Dotted portions of the free-energy curve represent geometrically inadmissible spherical caps. A flat interface corresponds to $h_{\rm eq}=0$, while complete encapsulation corresponds to $h_{\rm eq}=\pm2r$. Parameters are $R=15$~mm, $H=30$~mm, $V_f=\pi R^2H/2$, $\gamma_{1,2}=49$~dyn/cm, $\gamma_{1,air}=18$~dyn/cm, $\gamma_{2,air}=75$~dyn/cm, and $\theta_{1,s,air}=40^\circ$.}
\label{freeenergy}
\end{figure*}

Figure~\ref{freeenergy} (left) illustrates the free energy as a function of cap height. Geometric admissibility requires that the spherical cap fit within the cylinder. For sidewall contact, the cap cannot extend beyond a hemisphere without intersecting the cylindrical wall. For end-wall contact, a cap exceeding a hemisphere must have a sphere radius $(a^2+u^2)/(2u)$ no greater than $R$.

The dotted portions of the curve correspond to geometrically inadmissible spherical caps. Nevertheless, they provide a lower bound on the attainable free energy. For a prescribed contact-line position and fluid volume, any alternative interface satisfying the confinement constraints must have an interfacial area larger than that of the hypothetical spherical cap. Since the wetted solid areas remain unchanged, the corresponding free energy can only increase. Thus, wherever this lower bound exceeds an admissible minimum, the corresponding contact-line positions may be excluded from the minimization.

Figure~\ref{freeenergy} (right) shows the equilibrium cap height as a function of $\theta_{2,s,air}$. The discontinuities occur when the minimum free energies of the sidewall- and end-wall-contacting configurations are equal, but their corresponding cap heights differ. For the parameters considered, the geometrically inadmissible intervals lie entirely within the ranges of cap heights skipped at these transitions. The flat-interface condition, in contrast, occurs continuously along the admissible sidewall branch at $h=0$.

According to Eq.~\eqref{critical}, below the critical angle $\Delta\gamma_s<0$ and fluid~2 preferentially wets the wall, whereas above it $\Delta\gamma_s>0$ and fluid~1 preferentially wets the wall. This reversal provides a means of pinning the contact line without requiring a surface with precisely the critical contact angle. The boundary between two surface treatments is placed at the desired contact-line position, with the fluid-1-wetting surface below and the fluid-2-wetting surface above. At a flat interface the first-order change of fluid-fluid area vanishes. An upward displacement $\delta q>0$ then costs $-2\pi R\Delta\gamma_s^{\rm upper}\delta q>0$, whereas a downward displacement $\delta q<0$ costs $-2\pi R\Delta\gamma_s^{\rm lower}\delta q>0$. The energy thus has a local minimum at the chemical boundary. More generally, the derivative of the fluid-fluid area along the fixed-volume family is
\begin{equation}
 \frac{dA_{1,2}}{dq}=-\frac{4\pi R^2h}{R^2+h^2}.
\end{equation}
Consequently, at a treatment boundary a curved equilibrium interface can remain pinned if the one-sided derivatives of $F$ have opposite signs, i.e.,
\begin{equation}
 \Delta\gamma_s^{\rm upper}\leq
 -\frac{2\gamma_{1,2}Rh}{R^2+h^2}
 \leq\Delta\gamma_s^{\rm lower}.
 \label{pinrange}
\end{equation}
This inequality quantifies the range of cap heights compatible with a local energy minimum at the boundary, within the spherical-cap family. It reduces to the preceding sign criterion for $h=0$. This is an equilibrium design criterion, not a prediction of the maximum dynamic forcing that the contact line can withstand.

\section{Experimental realization}
Fluid 1 was FC-70 or silicone oil, and fluid 2 was aqueous. The measured contact angles in air were approximately $40^\circ$ for FC-70 and $20^\circ$ for silicone oil; their surface tensions were approximately 18 dyn/cm \cite{3M2019FC70,clearcoSilicone15}. The aqueous surface tension was approximately 75 dyn/cm, and the fluid-fluid interfacial tension was approximately 49 dyn/cm. Equation~\eqref{critical} gives critical aqueous contact angles of approximately $79^\circ$ and $77^\circ$, respectively. The untreated surface had an aqueous contact angle of $62^\circ$; applying a hydrophobic coating increased it to $111^\circ$ with little change in the organic-phase angles. Thus the two treatments lie on opposite sides of the predicted critical angle.

\begin{figure}[tb]
    \centering
    \includegraphics[width=.85\linewidth]{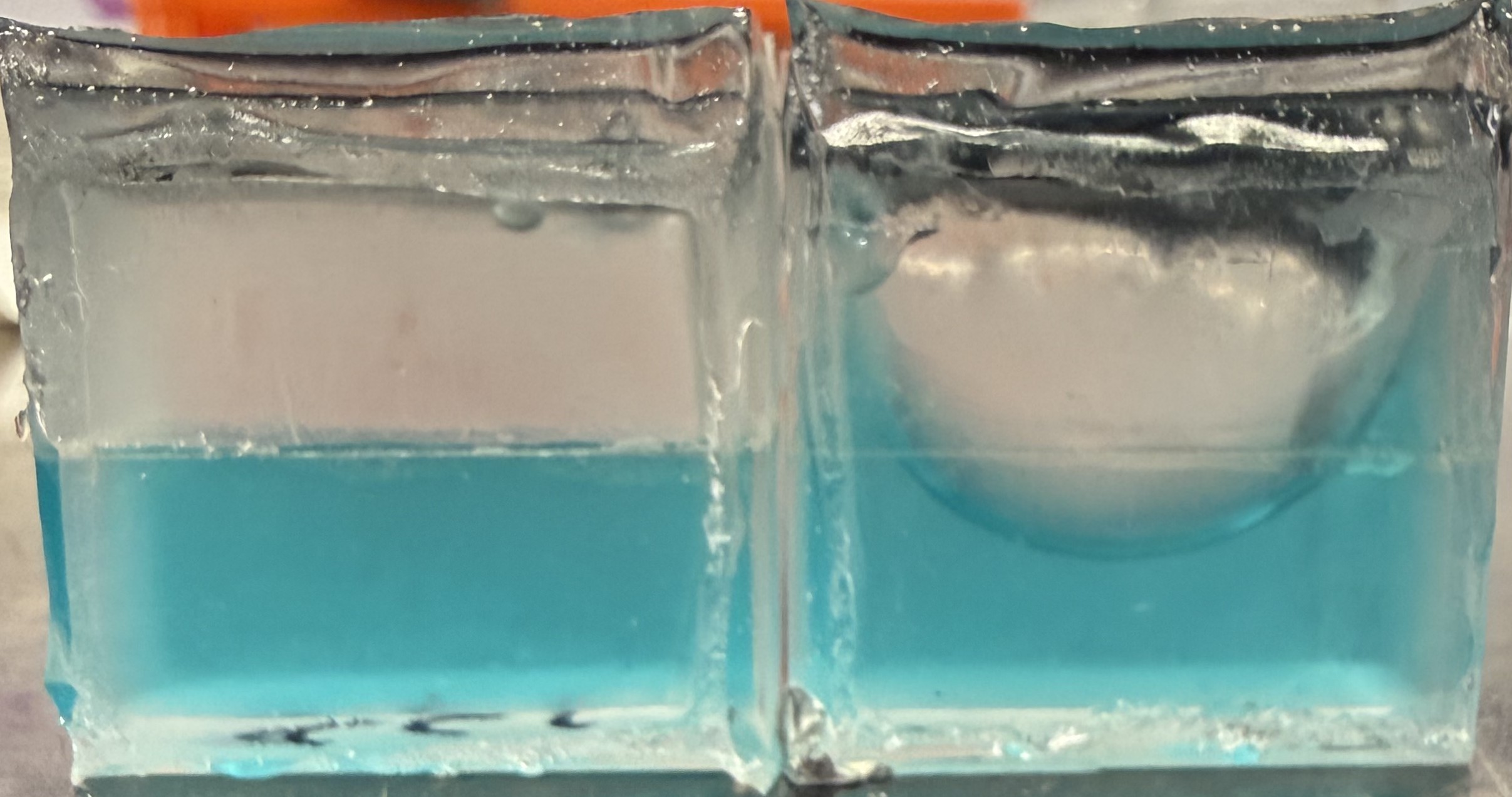}
    \caption{Comparison of nearly density-matched FC-70 and aqueous sodium polytungstate (SPT) in a modified cell (left) and a cell without modification (right). The aqueous phase spreads along the untreated wall, whereas the modified cell exhibits a nearly flat interface.}
    \label{fig:densityMatch}
\end{figure}

As a simple demonstration, equal volumes of FC-70 and nearly density-matched sodium polytungstate (SPT) solution were introduced into untreated and partially coated cells. As shown in Fig.~\ref{fig:densityMatch}, the untreated cell exhibited aqueous spreading along the wall, whereas the modified cell exhibited a nearly flat interface at the treatment boundary (Movie~S1). This observation illustrates the design principle. The more demanding tests are whether the constraint persists as the interface deforms toward instability.

\section{Pendent-drop Instability-Validation of Theory}
\begin{figure*}[t]
\centering
\includegraphics[width=.32\linewidth]{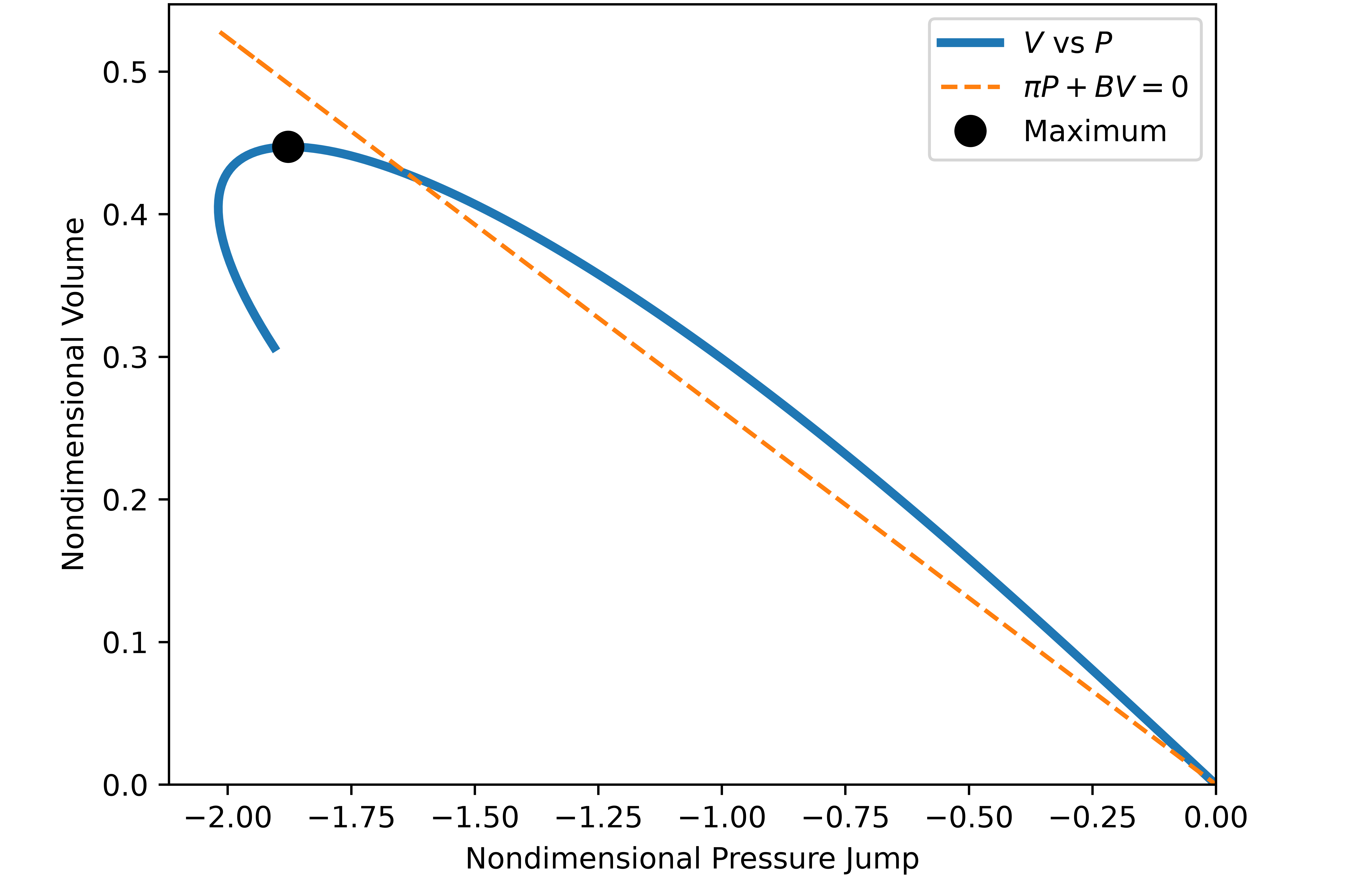}\hfill
\includegraphics[width=.32\linewidth]{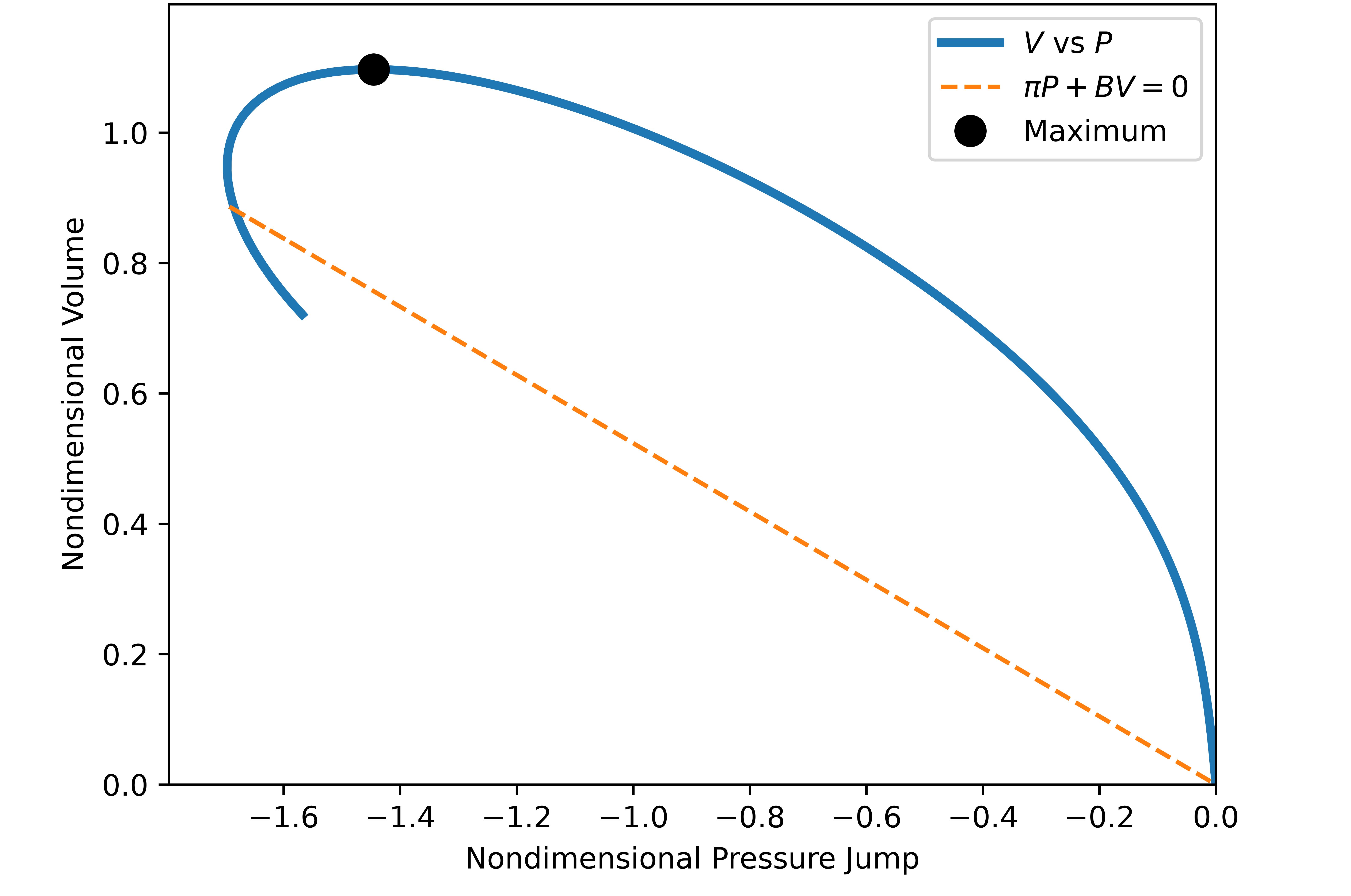}\hfill
\includegraphics[width=.32\linewidth]{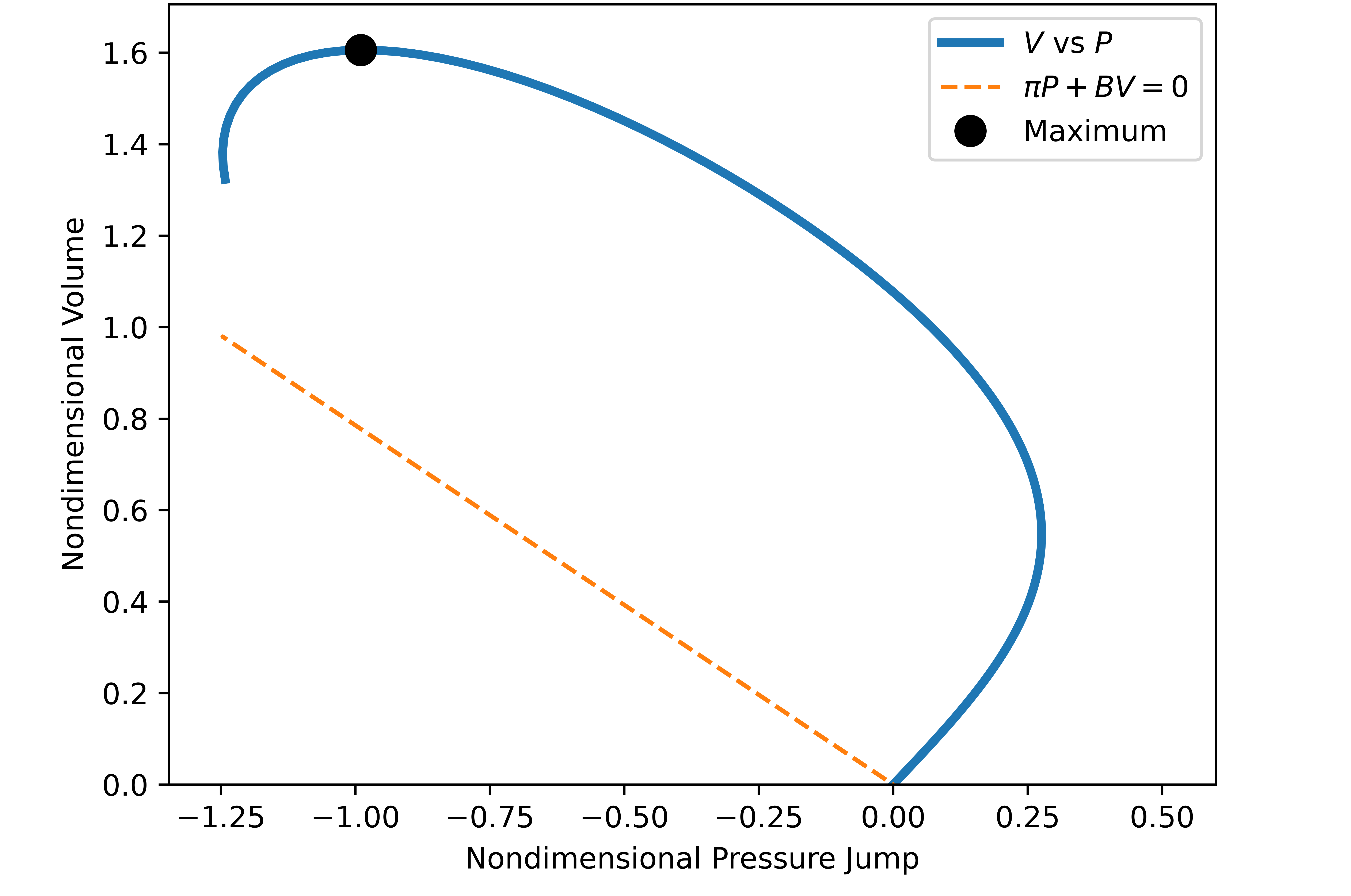}
\caption{Equilibrium volume-pressure curves for $Bo=12$ (left), $Bo=6$ (center), and $Bo=4$ (right). The maxima identify turning points; intersections of the nontrivial equilibrium curves with the straight line, Eq.~\eqref{branchline}, identify branch points. The three cases distinguish accessible asymmetric breakup, an inaccessible branch point, and symmetric breakup without a nontrivial branch point, respectively.}\label{curve}
\end{figure*}

A quantitative test of the pinned condition is provided by a pendent drop whose volume is increased at fixed Bond number. For a circular orifice of radius $b$, the dimensionless equilibrium interface $Z(r)$ satisfies
\begin{equation}
 P_0-Bo Z=\frac{1}{r}\frac{d}{dr}\left(\frac{rZ_r}{\sqrt{1+Z_r^2}}\right),
 \label{drop}
\end{equation}
with $Z_r(0)=0$, $Z(1)=0$ and
\begin{equation}
 2\pi\int_0^1 rZ\,dr=-V.
\end{equation}
Lengths are scaled by $b$, volume by $b^3$, and pressure by $\gamma_{1,2}/b$; $Bo=\Delta\rho gb^2/\gamma_{1,2}$. Following Ref.~\cite{johns2026shape}, Eq.~\eqref{drop} is solved for a range of pressures and the corresponding volumes are evaluated to construct the equilibrium curves in Fig.~\ref{curve}. Two distinct singularities of the equilibrium problem must be distinguished. The first is a turning point, where $dV/dP_0=0$ and the axisymmetric equilibrium branch reaches its maximum volume. The second is a branch point associated with a nonaxisymmetric disturbance.

The physical significance of the branch point is that it marks the condition at which the lighter fluid just begins to invade the heavier fluid. At this point, the interface becomes tangent to the pinned contact line, so that $Z_r(1)=0$. This geometric condition identifies the onset of the asymmetric mode. Integrating Eq.~\eqref{drop} over the circular cross section gives
\begin{equation}
 \pi P_0+BoV=\frac{2\pi Z_r(1)}{\sqrt{1+{Z_r}^2(1)}}.
\end{equation}
Thus the branch-point condition is represented in the volume-pressure plane by the straight line
\begin{equation}
 \pi P_0+BoV=0.
 \label{branchline}
\end{equation}
Its intersection with the nontrivial equilibrium curve identify branch points associated with asymmetric breakup. The turning point and branch point are distinct mechanisms for loss of equilibrium, and their order along the branch reached by increasing the volume determines which is accessible experimentally.

Figure~\ref{curve} illustrates three regimes reported in Ref.~\cite{johns2026shape}. For relatively large Bond numbers ($10\lesssim Bo<Bo_{\rm crit}$), the asymmetric branch point is encountered before the turning point on the branch issuing from the flat state, and asymmetric breakup is predicted. For intermediate Bond numbers ($5.5\lesssim Bo\lesssim10$), a branch point exists but is inaccessible before the turning point; symmetric breakup is predicted. For small Bond numbers ($Bo\lesssim5.5$), there is no nontrivial branch point and the turning point determines the critical volume. Here $Bo_{\rm crit}$ denotes the limiting Bond number for stability of the flat interface. The experimental range ($Bo=2.1$--4.3) lies entirely in the last regime. The predicted breakup is therefore symmetric. This distinction is of practical importance: the critical volume alone is not sufficient to identify the nature of the instability unless the competing singularities are also considered.

Test cells consisted of two chambers separated by a circular orifice. For FC-70 and water, the upper chamber was coated; for SPT and silicone oil, the lower chamber was coated. In each case the heavier fluid occupied the upper chamber. The treatment was selected to favor the organic phase on its side of the orifice. A syringe pump added the heavier liquid in increments of $1\,\mu$L while withdrawing an equal volume of the lighter liquid. An accelerometer measured the tilt of the cell. The volume at detachment was recorded in repeated experiments.
\begin{table}[t]
    \centering
    \caption{Comparison of measured and predicted breakup volumes (in $\mu$L) for each fluid pair at different Bond numbers. Values in parentheses represent the standard deviation of repeated measurements. Absolute percentage error is calculated as $\frac{|V_{\mathrm{meas}}-V_{\mathrm{pred}}|}{V_{\mathrm{pred}}}\times100\%$.}
    \resizebox{\linewidth}{!}{\begin{tabular}{cccccc}
        \hline
        \textbf{Bo} & \textbf{Fluids} & \textbf{Meas.} & \textbf{Pred.} & \textbf{Error (\%)} & \textbf{Tilt ($^\circ$)}\\
        \hline
        2.1 & water, FC70 & 43.7 (1.7) & 43.6 & 0.2 & 0.2\\
        \hline
        2.6 & water, FC70 & 108.3 (4.6) & 99.9 & 8.4 & 0.1\\
        \hline
        2.8 & water, FC70 & 107.0 (2.8) & 93.8 & 14.1 & 0.1\\
        \hline
        2.4 & 1.5 cSt oil, SPT & 101.0 (0.6) & 106.9 & 5.5 & 0.6\\
        \hline
        4.3 & 1.5 cSt oil, SPT & 64.1 (1.7) & 64.5 & 0.6 & 0.3\\
        \hline
        4.0 & 200 cSt oil, SPT & 71.9 (3.8) & 68.8 & 4.5 & 1.1\\
        \hline
    \end{tabular}}
    \label{tab: results}
\end{table}
All drops detached symmetrically, in agreement with the predicted breakup geometry for a pinned contact line. The absolute percentage error ranged from $0.2\%$ to $14.1\%$. Uncertainties in the orifice radius and interfacial tension contribute to uncertainty in the Bond number and hence in the predicted critical volume. Because the critical volume marks an instability threshold, small variations in these parameters can lead to appreciable changes in the predicted onset condition. The agreement in critical volumes, together with the observed breakup symmetry, is consistent with a pinned contact line.

\begin{figure}[tbp]
    \centering
    \begin{minipage}[b]{0.32\linewidth}
        \centering
        \includegraphics[width=\linewidth]{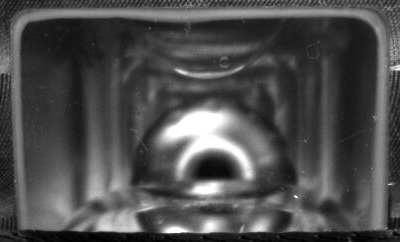}
    \end{minipage}
    \hfill
    \begin{minipage}[b]{0.32\linewidth}
        \centering
        \includegraphics[width=\linewidth]{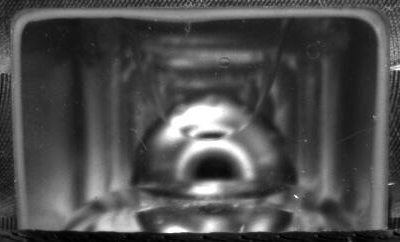}
    \end{minipage}
    \hfill
    \begin{minipage}[b]{0.32\linewidth}
        \centering
        \includegraphics[width=\linewidth]{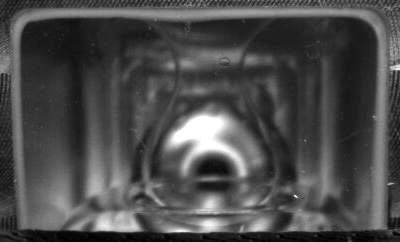}
    \end{minipage}
    \caption{Selected frames from Movie~S2 showing, from left to right, the growth of the pendent drop and its symmetric breakup.}
\label{fig: drops}
\end{figure}

Figure~\ref{fig: drops} shows selected frames from Movie~S2 illustrating the growth and symmetric breakup of a pendent drop.
\section{Faraday waves problem}
\begin{figure}[tbp]
\centering
\includegraphics[width=.48\linewidth]{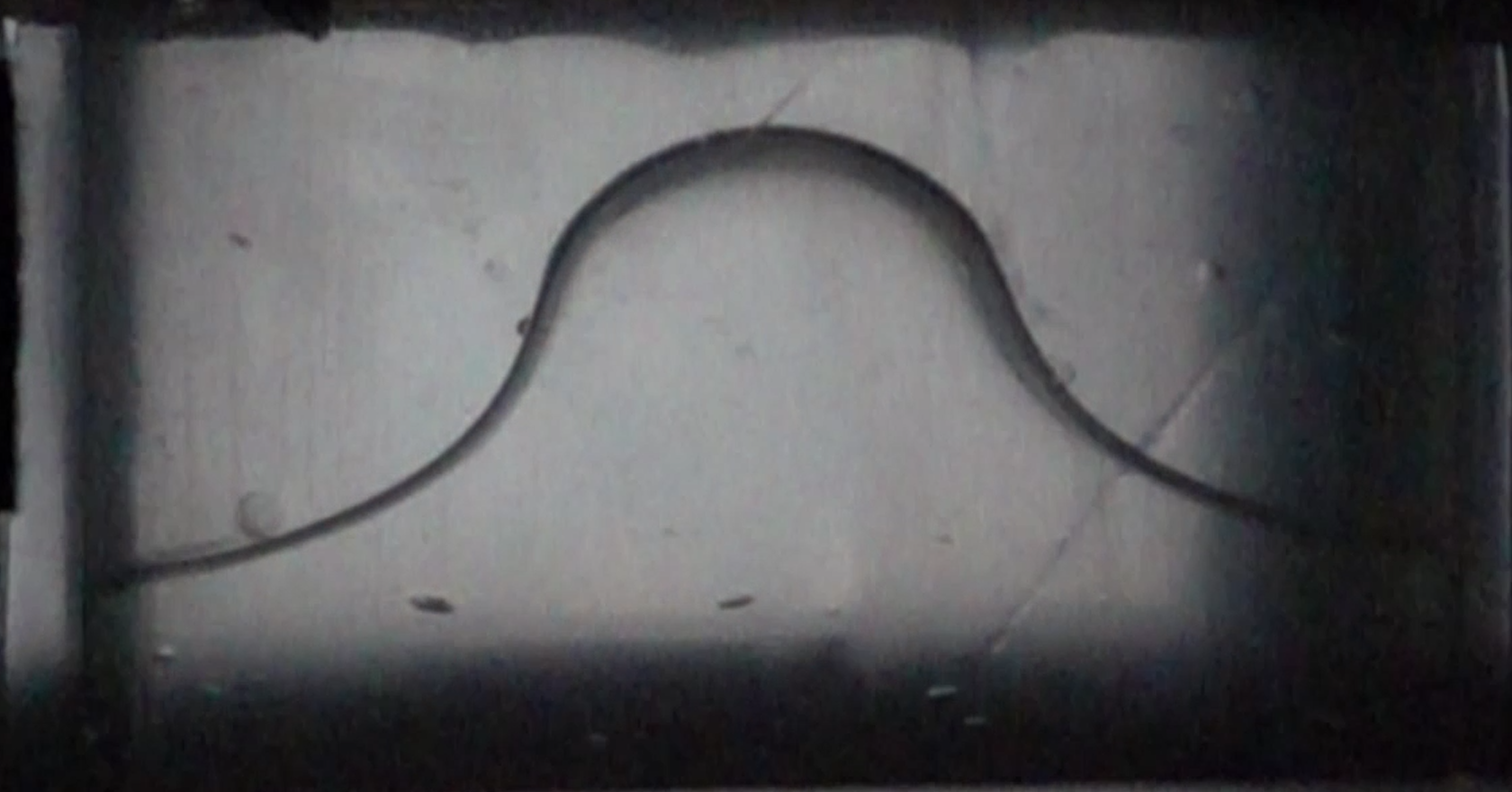}\hfill
\includegraphics[width=.48\linewidth]{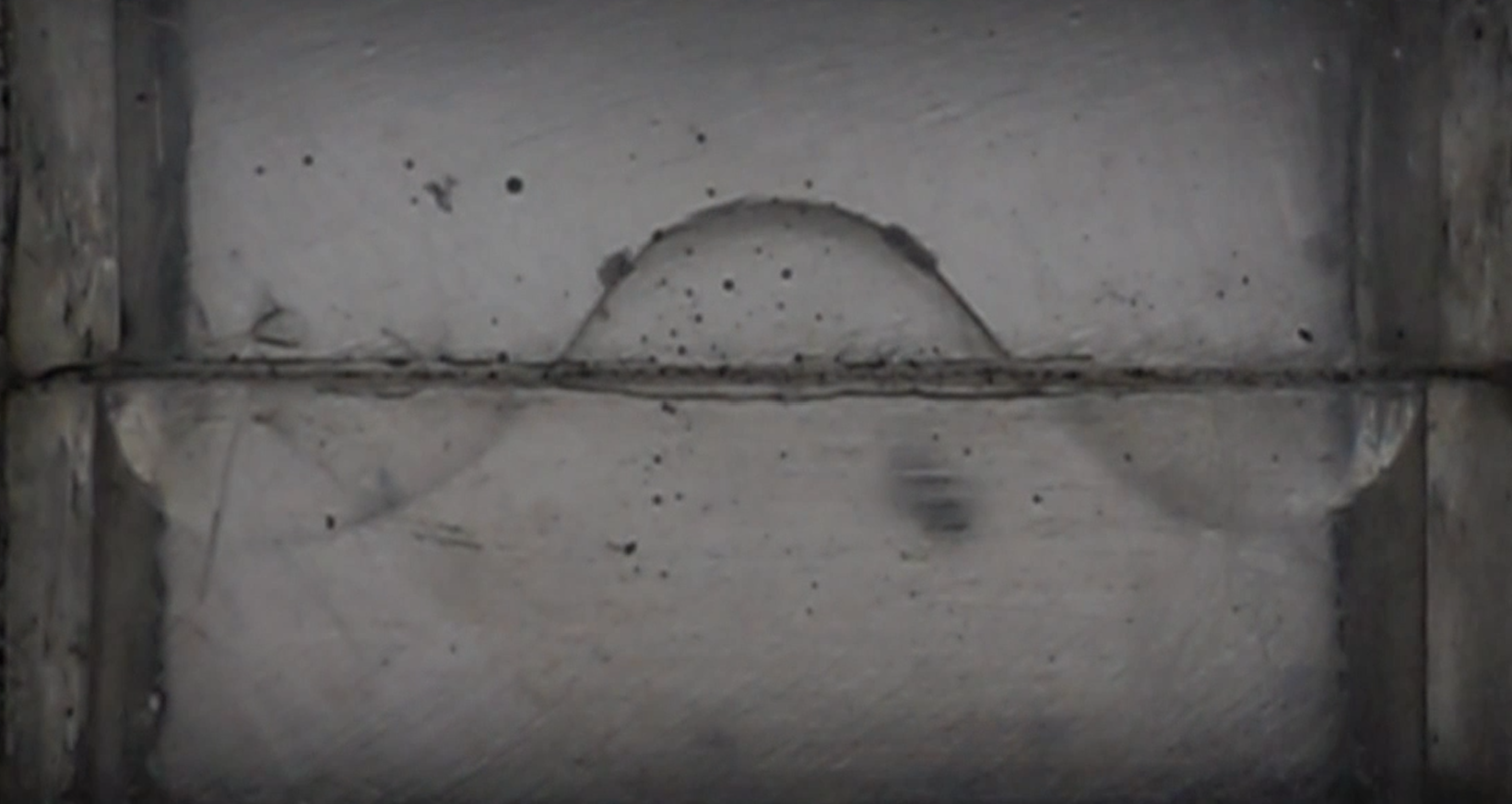}
\caption{Faraday waves with a moving contact line in an untreated cell (left, 3.9 Hz) and a pinned contact line in a coated cell (right, 4.4 Hz), both forced at 11 mm. Movies S3 and S4 show the respective motions.}
\label{fig: faraday_free}
\end{figure}

The purpose of this experiment is to demonstrate the contact-line constraint during oscillatory motion, rather than to test a prediction of the Faraday-wave threshold or mode. Equal volumes of FC-70 and water were subjected to oscillations normal to the interface. In the untreated cell the contact line moves along the wall, whereas in the coated cell it remains stationary while the interior interface oscillates (Fig.~\ref{fig: faraday_free}). Movies~S3 and S4 show these contrasting behaviors. The forcing frequencies differ between the two demonstrations; no comparison at identical forcing conditions, theoretical stability calculation, or quantitative validation of a wave mode is claimed.
\section{Conclusion}
The thermodynamic analysis identifies a critical contact angle separating opposite wetting preferences and provides a criterion for locating a passive contact-line constraint at a boundary between two surface treatments. The nearly density-matched experiment illustrates this reversal. More importantly, the pendent-drop experiments provide a quantitative test: the measured critical volumes and symmetric breakup agree with the predictions for a pinned circular boundary within the reported deviations. The Faraday experiments demonstrate that the contact line can remain stationary during oscillatory deformation. Together these results establish the usefulness of an equilibrium-based surface design for imposing contact-line conditions in experiments on interfacial stability, without implying that pinning persists under arbitrary forcing.
\begin{acknowledgments}
The authors gratefully acknowledge financial support from NSF under Grant Number 2422919.
\end{acknowledgments}
\bibliography{References_JW}
\end{document}